\documentclass[a4paper]{scrartcl}
\usepackage{amssymb}
\usepackage{amsmath}
\usepackage{amsthm}
\usepackage{thmtools}
\usepackage{latexsym}
\usepackage{enumitem}
\usepackage{graphicx,color}
\usepackage{hyperref}
\usepackage{dsfont}
\usepackage{tcolorbox}
\usepackage{stmaryrd}
\usepackage{natbib}
\usepackage[capitalise,nameinlink]{cleveref}
\usepackage{appendix}
\usepackage{todonotes}
\usepackage{mathtools}

\numberwithin{equation}{section}

\numberwithin{figure}{section}

\newcommand{\Z}{\mathcal{Z}}
\newcommand{\disc}[1]{\frac{1}{\kappa(#1)}}

\theoremstyle{plain}
\newtheorem{theorem}{Theorem}[section]
\newtheorem{proposition}[theorem]{Proposition}  

\newtheorem{lemma}[theorem]{Lemma}

\theoremstyle{definition}
\newtheorem{definition}[theorem]{Definition}

\newtheorem{example}[theorem]{Example}

\crefdefaultlabelformat{#2\textup{#1}#3}

\renewcommand{\d}{\mathrm{d}}
\newcommand{\E}{\mathbb{E}}

\title{On the concept of prospective reserves: unbiased predictors}

\author{Marcus C.~Christiansen \& Ole W.~Wendt}
\date{\today}

\begin{document}

\maketitle
\abstract{\noindent\textbf{Abstract}\\
In life insurance textbooks, prospective reserves are commonly  defined as conditional expected values of the remaining future insurance liabilities.
In Markov models, they can be calculated using Thiele's equation or equivalent formulas based on Kolmogorov's backward equation or the Chapman--Kolmogorov equation. 
In insurance practice, it can be observed that actuaries even apply these Markovian calculation methods to non-Markovian data, which, however, no longer aligns with the textbook definition of prospective reserves. This discrepancy can be found, for example, in German pension insurance and term life insurance.
We bridge the gap between textbook theory and actuarial practice by developing a new concept for the general definition of prospective reserves based on unbiasedness conditions.\\

}

\section{Introduction}

The prospective reserve of an individual life insurance contract, or a portfolio of such contracts, is a predictor of the remaining future liabilities.  There are  various ways to specify such a predictor.  Here, we present a concept that specifies the predictor in terms of  desirable unbiasedness properties. As these unbiasedness properties depend on the information model, our concept actually yields a range of different prospective reserves for each underlying information model. 

Our new approach encompasses both the common textbook definitions of prospective reserves and the calculations performed by actuaries when applying Markovian methods to non-Markovian data in insurance practice.  For example, German pension insurance  disregards non-Markovian effects by ignoring whether pensioners were active or disabled before retiring. German term life insurance typically distinguishes between smokers and nonsmokers, but the path dependency of mortality rates with respect to smoking behavior is ignored.    Using Markovian methods to calculate prospective reserves from non-Markovian data results in values that differ from those defined in textbooks. This discrepancy between theory and practice has existed for a long time. Our new approach can bridge this gap.

A look at current textbooks shows that prospective reserves are usually defined as conditional expected values of the remaining future liabilities. See, for example,  Asmussen \& Steffensen (2020), Koller (2012), and Milbrodt \& Helbig (1999).  Some textbooks, such as Dickson et al.~(2009), appear to use plain expectations, but here the condition is simply included in the definition of the liabilities.
Different information models are conceivable, which in turn lead to different conditions in the expected values, cf.~Norberg (1991). The information models used are usually monotonic over time, but non-monotonic approaches are also possible, cf.~Christian \& Furrer (2021).

If the Markov property does not hold in a multi-state model, this can be rectified by expanding the state space. This leads to semi-Markov models and other extensions. See, for example, Janssen \& Manca (2007) and Pluhar (2020).
Instead of making these state-space extensions, non-Markovian effects are often ignored in practice, and the Thiele equation and Kolmogorov equations--which are then incorrect--are used nonetheless. The calculated reserves then no longer represent conditional expected values. Our new approach provides, for the first time, a mathematically precise description of what is actually calculated then.

The paper is organized as follows: After introducing the modeling framework in section \ref{Section: Framework}, recalling the classical definition of prospective reserves in section \ref{Section:ClassicalDefinitions}, and introducing some short-hand notations in section \ref{Section: Mathematical Notation},  we formulate our new definitional framework for prospective reserve in section \ref{Section: New Definition}. Section \ref{Section: Explicit representations} gives explicit representations for the implicitly defined prospective reserves. The proofs of our main results are given  in section \ref{Section: Proofs}. Section \ref{Section: Discrete-time modeling} presents two examples from insurance practice.  Section \ref{Section: Conclusion} sums up the main findings.

\section{Life insurance modeling framework} \label{Section: Framework}

Let  $(\Omega, \mathcal{A} ,\mathbb{P} ,(\mathcal{F}_t)_{t \geq 0})$ be a filtered probability space, where the filtration is the completed natural filtration of a càdlàg jump process   $Z$ with values in a finite state space $\mathcal{Z}$.  The filtration is always right-continuous, see Last \& Brandt (1995, Theorem 2.2.4). The process $Z$ shall represent the status development of an individual life insurance policy.  For notational convenience, we  set $Z(0-)\coloneq Z(0)$.  
For $i,j \in \mathcal{Z}$,  $i \neq j$, we define the counting processes
$$ N^{ij}(t) := \sharp \{ u \in (0,t]: Z(u-)=i, Z(u)=j\}, \quad t \in [0,\infty),$$
which are adapted and càdlàg. We generally assume that 
\begin{align}\label{NijFiniteExpectation}
	\E \big[ |N^{ij}(t)|^2\big]< \infty, \quad t \in [0,\infty), \, i.j \in \mathcal{Z}, \, i\neq j.
\end{align}
For the counting processes the identity
\begin{equation} \label{Equation: Identity counting process}
	\mathds{1}_{\{Z(t)=i\}}- \mathds{1}_{\{Z(0)=i\}}=\sum_{\substack{j:j\neq i}}\big(N^{ji}(t)-N^{ij}(t)\big)
\end{equation}
holds for all $t\in[0,\infty)$, $i\in\Z$.
For $i,j \in \mathcal{Z}$,  $i \neq j$, let 
\begin{align}\label{DefOflambda}
 \lambda^{ij}(t):= \int_{(0,t]} \frac{1}{\mathbb{P}[Z(u-)=i]} \d \E[N^{ij}(u)], \quad t \in [0,\infty).
\end{align}
This integral always exists, but it may be infinite.
In this paper, we generally assume that
\begin{align}\label{FiniteLambdaAssumption}
	\lambda^{ij}(t)< \infty, \quad t \in [0,\infty), \, i,j \in \mathcal{Z}, \, i\neq j.
\end{align} 
If $Z$ is a Markov process, then $\lambda^{ij}$ is the cumulative transition intensity for a jump from $i$ to $j$. If Z is not Markovian, then $\lambda^{ij}$ is a type of averaged cumulative transition intensity, in which the path dependencies are averaged out.

Let $\kappa :[0,\infty) \rightarrow (\varepsilon,\infty)$ be a càdlàg function with finite variation on compacts, where $\varepsilon >0$.  The function $\kappa$ shall represent the value development of a riskless financial investment.
  The function 
$$  \Phi (t) := \int_{(0,t]} \frac{1}{\kappa(u-)} \d \kappa (u), \quad t \in [0,\infty),$$
is the cumulative interest intensity of the investment. Our assumptions on $\kappa$ guarantee that the latter integral exists and is finite. The function $\Phi$ is also càdlàg and has finite variation on compacts. 

The multistate process $Z$ triggers insurance payments.
The cumulative benefits minus premium payments  on the interval $[0,t] \subset [0,\infty)$ shall be given by 
\begin{equation} \label{Definition: Payment stream}
  B(t)= \sum_{i \in \mathcal{Z}}\int_{[0,t]} \mathds{1}_{\{Z(u-)=i\}} \d B^i(u) + \sum_{i,j:i \neq j}\int_{(0,t]} b^{ij}(u) \d N^{ij}(u),
\end{equation}
where we assume that the functions $B^i$ are càdlag and have  finite variation and   the functions $b^{ij}$ are 
bounded and càdlàg or càglàd.
In addition, we assume that the insurance contract has a finite time horizon of $[0,T] \subset [0,\infty)$, i.e.~
\begin{align}\label{FiniteContractHorizon}
	 \d B^i(t) =0 \textrm{ and } b^{ij}(t)=0  \textrm{ for all } t  \in (T,\infty),\, i,j, \in \mathcal{Z},\, i \neq j.
\end{align}
Our assumptions imply that $B$ is an adapted process with càdlàg paths of finite variation. In particular, $B$ is a seminartingale.

We follow Protter (2005) and implicitly always choose the càdlàg version of all semimartingales. This means that, in general, semimartingales are almost surely càdlàg in this paper. If not stated otherwise, all integrals are to be read as stochastic integrals. 

\section{Classical definition of the prospective reserve}\label{Section:ClassicalDefinitions}

At time $t \in [0,\infty)$, the discounted remaining future liabilities of the individual insurance policy is given by
$$ L(t)=\int_{(t,\infty)} \frac{\kappa(t)}{\kappa(u)}\d B(u) .$$
As this quantity is not $\mathcal{F}_t$-measurable, it needs to be predicted. Our assumptions in the previous section guarantee that $\E[|L(t)|] < \infty$ for all $t \in [0,\infty)$. In modern textbooks, the standard predictor for $L(t)$ is
\begin{align}\label{PointwiseDefinitionOfV}
	V(t) = \E\bigg[\int_{(t,\infty)} \frac{\kappa(t)}{\kappa(u)}\d B(u) \bigg| (Z(s))_{s \leq t}\bigg]
\end{align}
and is referred to as the \emph{prospective reserve at time} $t$, cf.~Asmussen \& Steffensen (2020, chapter V.3).  The latter equation defines $V$ almost surely at individual points in time, but not the entire process. The problem ist that the timeline is uncountable, meaning there is an uncountable number of zero-exception sets. 
\begin{proposition}\label{CadlagModOfV}
	There exists a semimartingale  $V$ that satisfies \eqref{PointwiseDefinitionOfV}.
\end{proposition}
\begin{proof}
	Equation \eqref{PointwiseDefinitionOfV} is almost surely equivalent to 
	\begin{align}\label{PointwiseDefinitionOfV2}
		V(t) = \kappa(t) \bigg( \frac{1}{\kappa(0)}\E[ L(0)| \mathcal{F}_t] - \int_{(0,t]} \frac{1}{\kappa(u)}\d B(u)  \bigg), \quad t \in [0,\infty).
	\end{align}
	Our assumptions in the previous section imply that $\kappa$ and  $t \mapsto \int_{(0,t]} \frac{1}{\kappa(u)}\d B(u)$ are adapted processes with càdlàg paths of finite variation. In particular, they are semimartingales. 
	The process  $t\mapsto \E[ L(0)| \mathcal{F}_t]$ is a martingale, which has an almost surely unique càdlàg modification, cf.~Protter (2005, chapter I.2). Using this modification in \eqref{PointwiseDefinitionOfV2} makes $V$ a 
	 semimartingle. 
\end{proof}
If $Z$ is a Markov process, then  \eqref{PointwiseDefinitionOfV} is equivalent to 
\begin{align}\label{ClassicalDefProspResAsExp}
	V(t) = \E\bigg[\int_{(t,\infty)} \frac{\kappa(t)}{\kappa(u)}\d B(u) \bigg| Z(t)\bigg].
\end{align}
To calculate this conditional expectation, we can use Thiele's equation:
Let $V^i$, $i \in \mathcal{Z}$, be the unique càdlàg, finite variation solution on $[0,T]$ of  the backward equation system
	\begin{align}\label{THieleEq}
		\d V^i(t)= - \d B^i(t) + V^i(t-) \d \Phi(t) - \sum_{j:j \neq i} (b^{ij}(t)+ V^j(t)-V^i(t)) \d \lambda^{ij}(t)
	\end{align}
	with terminal value $V^i(T)=0$. For the existence and uniqueness, see Proposition \ref{Prop:Thielehasuniquesolution}, which slightly generalizes Milbrodt \& Helbig (1999, chapter 10.C).
	Then, from this solution $V^i$, $i \in \mathcal{Z}$, we can almost surely reconstruct  $V$ as
\begin{align}\label{SolutionOfThieleIsTheReserve}
 V(t)=\sum_{i \in \mathcal{Z}} \mathds{1}_{\{Z(t)=i\}} V^i(t), \quad t \in [0,T],
\end{align}
cf.~Milbrodt \& Helbig (1999, chapter 10.C).
Applying the product rule to 
\begin{align}\label{DefOfVtilde}
	\tilde{V}(t)\coloneq \frac{1}{\kappa(t)}V(t), \quad t \in [0,\infty),
\end{align} 
and using that $\d \frac{1}{\kappa(t)}=\frac{-\kappa(\d t)}{\kappa(t)\kappa(t-)}$, cf. Last \& Brandt (1995, Corollary A4.8), we obtain the equation
\begin{equation}\label{Equation: discounted Thiele equation}
	\d\tilde{V}^i(t) = -\frac{1}{\kappa(t)}\d B^i(t) - \sum_{j:j\neq i} \bigg(\frac{1}{\kappa(t)}b^{ij}(t)+\tilde{V}^j(t)-\tilde{V}^i(t)\bigg)\d\lambda^{ij}(t), 
\end{equation}
which is equivalent to Thiele's equation \eqref{THieleEq}.

While current textbooks use 
\eqref{PointwiseDefinitionOfV} as the definition of $V$ and  derive  \eqref{THieleEq}\& \eqref{SolutionOfThieleIsTheReserve} as a conclusion,  there  are some papers  that define $V$ by \eqref{THieleEq}\&\eqref{SolutionOfThieleIsTheReserve} and  prove  \eqref{PointwiseDefinitionOfV}  as a conclusion. The  latter approach is advantageous when insurance payments are allowed to depend on the prospective reserve, cf.~Djehiche \& Löfdahl (2016).

Reserves have traditionally been viewed as portfolio quantities, but modern insurance regulation emphasises an individual perspective. From a pure portfolio perspective, the prospective reserve could simply be defined as the plain expectation
\begin{align*}
	V(t) = \E\bigg[\int_{(t,T]} \frac{\kappa(t)}{\kappa(u)}\d B(u) \bigg].
\end{align*}
However,  this definition of $V$ exposes the insurer to significant lapse risk in the event of  adverse selection. Furthermore, the fairness of such an approach is questionable, not only with regard to lapse or contract modifications, but also when surplus is attributed in with-profit life insurance.

In insurance practice, we can find various examples where actuaries use Markovian calculation techniques even when the empirical data do not support the Markov assumption. In this case, the transition rates $\lambda^{ij}$ according to  \eqref{DefOflambda} are not transition rates in the usual sense, but rather averaged rates in which the path dependencies are averaged out. Such averaged rates result when statistical estimation methods developed for Markovian data are applied to non-Markovian data. Without the Markov property, the solution of \eqref{THieleEq} and \eqref{SolutionOfThieleIsTheReserve} does not satisfy
\eqref{ClassicalDefProspResAsExp}.  Until now, it has been unclear in the actuarial literature what exactly actuaries are calculating when they use Markovian calculation techniques in settings that do not strictly satisfy the  Markov property. 
Understanding this is important not only to ensure that the insurer has sufficient reserves, but also to identify potential lapse risk and uphold the principles of fairness when contracts are modified and surplus is redistributed.

\section{Mathematical notation} \label{Section: Mathematical Notation}

Let $X$ be a  semimartingale and  $(a,b] \subset [0,\infty)$ some time interval.  For   any bounded adapted càdlàg process  $J$,  consider  the equation
\begin{align}\label{InfinitesimalMartingale}
	\E \bigg[ \int_{(c,d]}  J(t-) \d X(t) \Bigg]=0, \quad (c,d] \subset (a,b].
\end{align}
If equation \eqref{InfinitesimalMartingale}  holds for all bounded càdlàg processes $J$ with the property that $J(t-)$ is $\sigma(Z(s): s < t)$-measurable for all $t \in (0,\infty)$, then we  use the  symbolical shorthand notation
\begin{align*}
	\E \big[  \d X(t) \big| (Z(s))_{s <t}\big]=0, \quad t \in (a,b].
\end{align*}
If equation \eqref{InfinitesimalMartingale}  holds  for all bounded càdlàg processes $J$ with the property that $J(t-)$ is $\sigma(Z(t-))$-measurable for all $t \in (0,\infty)$, then we  use the  symbolical shorthand notation
\begin{align*}
	\E \big[  \d X(t) \big| Z(t-)\big]=0, \quad t \in (a,b].
\end{align*}
If equation \eqref{InfinitesimalMartingale}  holds for all  bounded càdlàg processes $J$ which are deterministic, then we  simply write 
\begin{align*}
	\E \big[  \d X(t) \big]=0, \quad t \in (a,b].
\end{align*}

\section{Prospective reserves as unbiased predictors} \label{Section: New Definition}

The insurer's assets in the balance sheet include own funds and reserves for the insurance liabilities.
 The reserves are appropriately sized if no systematic adjustment payments are required between the own funds and the reserves during the insurance policy term. In other words, the reserves are unbiased. Unsystematic adjustment payments are unavoidable because future insurance payments are random.  The adjustment payments correspond exactly to the share of  insurance benefits and premiums that is not offset by savings and withdrawals from the reserve, as well as by interest income from the reserve.   If we consider an individual insurance contract with insurance payment process $B$ and  reserve process $V$, then the aggregated adjustment payments  on $[0,t]$  are given by 
\begin{align}\label{BSDE}
 M(t) := \int_{(0,t]}\Big(	\d B(u) +\d V(u)-  V(u-) \d \Phi(u)  \Big), \quad t \in [0,T].
\end{align} 
To ensure that the reserve $V$ is adequate and fair from a best-estimate perspective, $M$ should average to zero. In this case, we can say that $V$ is unbiased. However,  there are different observation times, and the average-zero condition can be specified in various ways. Assuming that we are currently at time $t \in [0, T)$, Table 1 
defines six different forms of unbiasedness. In each of the six conditions, we implicitly assume that (conditional) expectations actually exist. 

\begin{table}[h]
 \centering
	\begin{tabular}{l|l} 
	 static grouping   &  dynamic grouping\\
	\hline \hline
 (a1)\phantom{$\bigg|$} $\E\Big[ \int_{(t,T]} \frac{\kappa(t)}{\kappa(u)} \d M(u)\Big]=0$ & (a2)\phantom{$\bigg|$}  $\E\big[ \d M(u) \big]=0, \; u \in (t,T] $\\
 \hline
 (b1)\phantom{$\bigg|$} $\E\Big[ \int_{(t,T]} \frac{\kappa(t)}{\kappa(u)} \d M(u)\Big| Z(t) \Big]=0$ & (b2)\phantom{$\bigg|$} $\E\big[ \d M(u) \big|Z(u-) \big]=0 , \; u \in (t,T]$\\
 \hline
 (c1)\phantom{$\bigg|$} $\E\Big[ \int_{(t,T]} \frac{\kappa(t)}{\kappa(u)} \d M(u)\Big| (Z(s))_{s \leq t} \Big]=0$ &(c2)\phantom{$\bigg|$}  $\E\big[ \d M(u) \big|(Z(s))_{s < u} \big]=0, \; u \in (t,T] $\\
\end{tabular}
\caption{Unbiasedness Conditions}
\end{table}

In the first row of Table 1, we rule out systematic adjustment payments for the total reserve of the insurance portfolio. In the second row of Table 1, we require that there are also no systematic adjustment payments on the level of sub-portfolios grouped by the current state of the insured. In the third row of Table 1, we require that there are even no systematic adjustment payments on the more granular level of sub-portfolios grouped by the current state and the past pattern of states.

In the left column of Table 1, the sub-portfolios are static in the sense that they are determined at time $t$ and remain unchanged thereafter over the interval $(t,T]$. In the right column of Table 1, the composition of the sub-portfolios changes dynamically over the interval $(t,T]$.

As there are no liabilities anymore at time $T$ or thereafter, we always require that 
\begin{align}\label{BSDE2}
	V(t) = 0, \quad t \in [T,\infty). 
\end{align} 
We are looking for   semimartingales $V$ that satisfy  \eqref{BSDE2} and are unbiased according to Table 1. 
\begin{theorem} \label{TheoreM:ExistenceUniqueness}~
	Let $V$ be a semimartingale with property \eqref{BSDE2} and $M$ be defined by \eqref{BSDE}. Then it holds:
	\begin{itemize}
		\item[(i)] There always exists a $V$ such that $M$ satisfies (a1). There is a unique variant where $V$ is bounded and deterministic. 
		\item[(ii)] There always exists a $V$ such that $M$ satisfies (a2). There is a unique variant where $V$ is bounded and deterministic. 
		\item[(iii)] There always exists a $V$ such that $M$ satisfies (b1). There is an almost surely unique variant where, at each time $t$, $V(t)$ is integrable and measurable with respect to the completed sigma-algebra generated by $Z(t)$.
		
		\item[(iv)] There always exists a $V$ such that $M$ satisfies (b2). There is an almost surely unique variant where $V$ is bounded and, at each time $t$, $V(t)$ is measurable with respect to the sigma-algebra generated by $Z(t)$.
		\item[(v)] There always exists a $V$ such that $M$ satisfies (c1). There is an almost surely unique variant where, at each time $t$, $V(t)$ is integrable. 
		\item[(vi)] There always exists a $V$ such that $M$ satisfies (c2). There is an almost surely unique variant where, at each time $t$, $V(t)$ is integrable.
\end{itemize}
\end{theorem}
The conditions (a1) and (a2) consider  averages across the entire portfolio. As a consequence, the semimartingale $V$ does not need to distinghuish individual paths and can be deterministic,  see Theorem \ref{TheoreM:ExistenceUniqueness}(i)\&(ii).

The conditions (b1) and (b2) consider averages across sub-portfolios grouped by the current state of the insured. Accordingly,  the semimartingale $V$ also just needs to distinguish the current state of the insured, see Theorem \ref{TheoreM:ExistenceUniqueness}(iii)\&(iv).

The conditions (c1) and (c2) are path-dependent criteria. Therefore,  the semimartingale $V$ also needs to be path-dependent, see Theorem \ref{TheoreM:ExistenceUniqueness}(v)\&(vi).

Theorem \ref{TheoreM:ExistenceUniqueness} motivates the following definition.

\begin{definition}[prospective reserve]\label{DefProspReserve}
	Let $V$ be a semimartingale and $M$ be defined by \eqref{BSDE}. 	We call $V$ a prospective reserve if  \eqref{BSDE2} and one of the following conditions is satisfied: 
	\begin{itemize}
		\item[(A1)]  $V$ is bounded and deterministic.  $M$ satisfies (a1).
		\item[(A2)]  $V$ is bounded and deterministic.  $M$ satisfies (a2). 
		\item[(B1)]  At each time $t$, $V(t)$ is integrable and measurable with respect to the completed sigma-algebra generated by $Z(t)$.  $M$ satisfies (b1).
		\item[(B2)]  $V$ is bounded and, at each time $t$, $V(t)$ is measurable with respect to the sigma-algebra generated by $Z(t)$. $M$ satisfies (b2).
		\item[(C1)]  At each time $t$, $V(t)$ is integrable.  $M$ satisfies (c1).
		\item[(C2)]  At each time $t$, $V(t)$ is integrable.  $M$ satisfies (c2).
	\end{itemize} 
\end{definition}

\section{Explicit representation of prospective reserves} \label{Section: Explicit representations}

We now  determine explicit representations of the six prospective reserves of Definition \ref{DefProspReserve}.
In the following theorem, let   $(V^i)_{i \in \mathcal{Z}}$ denote the unique solution of Thiele's equation \eqref{THieleEq}.
\begin{theorem}\label{Theorem:RepresProspRes}
	In the six  cases of Definition \ref{DefProspReserve}, the prospective reserve at time $t \in [0,T]$ is (almost surely) equal to
\begin{itemize}
	\item[(A1)] $V(t)= \E \big[ \int_{(t,T]} \frac{\kappa(t)}{\kappa(u)}\d B(u)\big]$,
	\item[(A2)] $V(t)= \E \big[ \int_{(t,T]} \frac{\kappa(t)}{\kappa(u)}\d B(u)\big]$,
	\item[(B1)] $V(t)= \E \big[ \int_{(t,T]} \frac{\kappa(t)}{\kappa(u)}\d B(u)\big| Z(t)\big]$,
	\item[(B2)] $V(t)= \sum_{i \in \mathcal{Z}} \mathds{1}_{\{Z(t)=i\}}V^i(t)$,
	\item[(C1)] $V(t)= \E \big[ \int_{(t,T]} \frac{\kappa(t)}{\kappa(u)}\d B(u)\big| (Z(s))_{s \leq t}\big]$,
	\item[(C2)] $V(t)= \E \big[ \int_{(t,T]} \frac{\kappa(t)}{\kappa(u)}\d B(u)\big| (Z(s))_{s \leq t}\big]$.	
\end{itemize} 	
\end{theorem}
The following conclusions follow directly from this theorem:
	\begin{itemize}
		\item The prospective reserves of type (A1) and (A2) are equivalent. 
		\item The prospective reserves of type (B1) and (B2) are equivalent if $Z$ is a Markov process. 
		\item The prospective reserves of type (C1) and (C2) are equivalent. 
	\end{itemize}
If $Z$ is not Markovian, then (B1) and (B2) are usually different. For an example of this difference, see Christiansen \& Djehiche (2025).  More generally, the difference can be seen by comparing Thiele's equation equation \eqref{THieleEq}  with the   non-monotone Thiele equation in Christiansen \& Furrer (2021).

\section{Proofs of Theorem \ref{TheoreM:ExistenceUniqueness} and Theorem \ref{Theorem:RepresProspRes}}\label{Section: Proofs}

In the proofs, it is mathematically more convenient to work with the discounted prospective reserve $\tilde{V}$ rather than $V$. For the definition of $\tilde{V}$,  see \eqref{DefOfVtilde}.
\begin{lemma}\label{Lemma:EquivOfDiscountedBSDE}
	Definition \eqref{BSDE} and condition \eqref{BSDE2} are equivalent to the equation
	 \begin{equation} 
 M(t) = \int_{(0,t]}\Big( 	\d B(u) +\kappa(u)\d \tilde{V}(u)  \Big), \quad t \in [0,T].
 \label{BSDEtilde}
	 \end{equation} 
	 and the condition
	 \begin{align}\label{BSDE2tilde}
	 	\tilde V(t) = 0, \quad t \in [T,\infty). 
	 \end{align} 	 
\end{lemma}
\begin{proof} 	The equations \eqref{BSDE2} and \eqref{BSDE2tilde}  are equivalent since $\kappa$ is strictly positive.
	Appying the product rule on $\tilde{V}(t)=\disc{t}V(t)$ and  using that $\d \disc{t}=\frac{-\kappa(\d t)}{\kappa(t)\kappa(t-)}$, cf.~Last \& Bandt (1995, Corollary A4.8), we get
	\begin{align*}
		\d\tilde{V}(t) &= \disc{t}\d V(t) + V(t-)\d\disc{t} \\
		&=  \disc{t}\d V(t) - \frac{1}{\kappa(t)}V(t-)\d\Phi (t)
 \end{align*}
on $(0,T]$. The latter equation  implies that
\begin{align}\label{VtildeVtransformation}\begin{split}
	\kappa(t)	\d\tilde{V}(t)=  \d V(t) - V(t-)\d\Phi (t)
\end{split}\end{align}
on $(0,T]$, and this means that  \eqref{BSDE} and \eqref{BSDEtilde} are equivalent.
\end{proof}
Since we assumed that the sojourn payment functions $B^i$, $i \in \mathcal{Z}$, have finite variation, the transition payment functions $b^{ij}$, $i \neq  j$, are bounded and assumption \eqref{FiniteContractHorizon} holds, there exist finite constants $c_1,c_2$ such that 
the total variation of $B$ is bounded by
\begin{align}\label{VariationOfB}
	\int_{[0,\infty)} |\d B(u)| \leq c_1 + c_2  \sum_{i,j:i \neq j} N^{ij}(T).
\end{align}
Likewise,  there exist finite constants $\tilde c_1,\tilde c_2$ such that 
\begin{align}\label{VariationOfBdiscounted}
	\int_{[0,\infty)} \frac{1}{\kappa(u)}|\d B(u)| \leq \tilde c_1 + \tilde c_2  \sum_{i,j:i \neq j} N^{ij}(T).
\end{align}
We will now present the proofs of Theorem \ref{TheoreM:ExistenceUniqueness} and  Theorem  \ref{Theorem:RepresProspRes} in several steps. Throughout the proofs, we replace \eqref{BSDE}\&\eqref{BSDE2} by \eqref{BSDEtilde} \&\eqref{BSDE2tilde} based on Lemma \ref{Lemma:EquivOfDiscountedBSDE}.
\begin{proof} [Proof of Theorem \ref{TheoreM:ExistenceUniqueness} (i)\&(ii) and Theorem \ref{Theorem:RepresProspRes} (A1)\&(A2)] 
	Let $\tilde V$ be the unique càdlàg function defined by 
	$$\tilde V(t) = \E\bigg[\int_{(t ,\infty)}\frac{1}{\kappa(u)}\d B(u)\bigg], \quad t \in [0,\infty) .$$
	 Due to Proposition \ref{CampbellTheorem}, we necessarily have
	$$\kappa(u) \d \tilde{V}(u) =-\kappa(u) \frac{1}{\kappa(u)} \d \mathbb{E}[B(u)]= -\d \mathbb{E}[B(u)],$$
	and plugging this equation into \eqref{BSDEtilde} gives
	$$ M(t)= B(t)-B(0) - \mathbb{E}[B(t)]+ \mathbb{E}[B(0)].$$
	By proposition \ref{CampbellTheorem}, this implies the unbiasedness conditions (a1)\&(a2).
	Equation \eqref{BSDE2tilde} is true because of \eqref{FiniteContractHorizon}. By applying the dominated convergence theorem with the majorants \eqref{VariationOfB} and \eqref{VariationOfBdiscounted}, which are both integrable according to assumption \eqref{NijFiniteExpectation}, we can show that the function $\tilde V$ is càdlàg. The finite expectation of the majorant \eqref{VariationOfBdiscounted} is an upper bound for both the absolute value and the  total variation of $\tilde V$. By definition, the process $\tilde V$ is deterministic, which implies that it is adapted. 
    Altogether, this means that the semimartingale $V:=\kappa \tilde V$ has all the properties of Theorem \ref{TheoreM:ExistenceUniqueness}(i)\&(ii). Furthermore, $V$ satisfies the equations (A1) and (A2) of Theorem \ref{Theorem:RepresProspRes}. 
    
	The only thing left to do is to prove the uniqueness of $V$ according to Theorem  \ref{TheoreM:ExistenceUniqueness} (i)\&(ii). Suppose that  $V'= \kappa\tilde V'$ is another semimartingale with the properties (i) or (ii) of Theorem  \ref{TheoreM:ExistenceUniqueness}.  The equations \eqref{BSDEtilde} and \eqref{BSDE2tilde} imply that 
	\begin{align}\label{Consequenceof7172}\begin{split}
	 		\tilde V(t) - \tilde V'(t) &= \int_{(t \wedge T, T]}   \frac{1}{\kappa(u)} \kappa(u) \Big( \d \tilde V(u) - \d \tilde V'(u) \Big) \\
	 		&= \int_{(t \wedge T, T]}   \frac{1}{\kappa(u)} \Big( \d M(u)-\d M'(u)\Big) .
	\end{split}\end{align}
	By taking expectations on both sides, using that $\tilde V$ and $\tilde V'$   are deterministic, applying  Proposition \ref{CampbellTheorem},  and using the unbiasedness properties (a1) or (a2),  we can conclude that 
	$\tilde V(t)- \tilde V'(t)=0$ .  This verifies  the uniqueness  claimed in  Theorem \ref{TheoreM:ExistenceUniqueness}(i)\&(ii)..
\end{proof}
\begin{proof} [Proof of Theorem \ref{TheoreM:ExistenceUniqueness} (v)\&(vi) and Theorem \ref{Theorem:RepresProspRes} (C1)\&(C2)] 
	Let $\tilde V$ be the almost surely unique  semimartingale that satisfies
	$$\tilde V(t) = \E\bigg[\int_{(t  ,\infty)}\frac{1}{\kappa(u)}\d B(u)\bigg| \mathcal{F}_t\bigg].$$
	The fact that this collection of conditional expectations indeed  has a càdlàg modification can be proven similar to Proposition \ref{CadlagModOfV}.	The random variable $\tilde V(t)$ is integrable because of   \eqref{VariationOfBdiscounted}  and \eqref{NijFiniteExpectation}.  
		Let  $A$ be a càdlàg modification of the martingale
	$$ A(t) = \E\bigg[\int_{(0  ,T]}\frac{1}{\kappa(u)}\d B(u)\bigg| \mathcal{F}_t\bigg] .$$
	Integrability is ensured by  \eqref{VariationOfBdiscounted}  and \eqref{NijFiniteExpectation}. 	For the existence of a càdlàg modification, see Protter (2005, chapter I.2, p.8).
	Because of the adaptedness of $B$, we have
	$$A(t) = \E\bigg[\int_{(0, T]}\frac{1}{\kappa(u)}\d B(u)\bigg\vert \mathcal 
	F_t\bigg] = \int_{(0,t]}\frac{1}{\kappa(u)}\d B(u) +\tilde{V}(t),$$
	and together with \eqref{BSDEtilde}, we get
		$$ M(t) = \int_{(0,t]} \kappa(u) \d A(u). $$
	This means that $M$ is a martingale, see  Theorem 11 on p.161 in Protter (2005). One can show that $\Vert A\Vert_{\mathcal{H}^2}<\infty$ by applying the Burkholder-Davis-Gundy inequality (cf. Protter (2005), Theorem 48, p.195), Doob's inequality (cf. Klenke (2020), Exercise 21.4.1) and using \eqref{NijFiniteExpectation}.
	Due to the martingale property of $A$,  we almost surely have 
	$$ \E\bigg[ \int_{(t,T]} \frac{\kappa(t)}{\kappa(u)} \d M(u)\bigg| (Z(s))_{s\leq t}\bigg]= \kappa(t) \E[A(T)-A(t) | \mathcal{F}_t]=0,$$
	which is the unbiasedness condition (c1).  Since 
	$$ \int_{(0,t]} J(u-)\d M(u) = \int_{(0,t]} J(u-)\kappa(u) \d A(u)$$
	is still a martingale for any adapted, bounded càdlàg process $J$, the unbiasedness  condition (c2) is also satisfied. 
 	 Altogether, this means that the semimartingale $V:=\kappa \tilde V$ has all the properties of Theorem \ref{TheoreM:ExistenceUniqueness}(v)\&(vi). Furthermore, $V$ satisfies the equations (C1) and (C2) of Theorem \ref{Theorem:RepresProspRes}. 
 	 
 	 It is left to show the uniqueness of $V$ according to Theorem  \ref{TheoreM:ExistenceUniqueness} (v)\&(vi).
 	 Suppose that  $V'= \kappa\tilde V'$ is another semimartingale with the properties (v) or (vi) of Theorem  \ref{TheoreM:ExistenceUniqueness}.
		Then \eqref{BSDEtilde} and  \eqref{BSDE2tilde} almost surely imply equation \eqref{Consequenceof7172}.
		Taking conditional expectations with respect to $\mathcal{F}_t$ on both sides of \eqref{Consequenceof7172} almost surely yields  $\tilde V(t)- \tilde V'(t)=0$ if $M'$ satisfies (c1). Now suppose that $M'$ satisfies property (c2). We necessarily have that 
	\begin{align*}	
	\E\big[ \mathds{1}_C (\tilde V(t) - \tilde V'(t))  \big] &=\E \bigg[ \mathds{1}_C \int_{(t,T]} \frac{1}{\kappa(u)} \d (M'-M)(u) \bigg]\\
	&=\lim_{n \rightarrow \infty}\E \bigg[  \int_{(t,T]} \frac{1}{\kappa(\lceil u2^n \rceil 2^{-n})} J(u-)\d (M'-M)(u) \bigg]
	\end{align*}
	for $J(u):=\mathds{1}_C \mathds{1}_{[t,\infty)}(u)$ and any $C \in \sigma(Z(u):u \leq t)$. In the last line, the function $u \mapsto 1/\kappa(\lceil u2^n \rceil 2^{-n})$ is piecewise constant, and by applying the property (c2) on each constant part, we get that the expectation is zero. This means that 
	$	\E[ \mathds{1}_C (\tilde V(t) - \tilde V'(t))  ] =0$ for all  $C \in \sigma(Z(u):u \leq t)$, which implies that 	the $ \mathcal{F}_t$-measurable random variable $\tilde V(t)-\tilde V'(t)$ is almost surely zero.  This verifies the uniqueness statements of  Theorem \ref{TheoreM:ExistenceUniqueness}(v)\&(vi).
\end{proof}

\begin{proof}[Proof of Theorem \ref{TheoreM:ExistenceUniqueness} (iii) and Theorem \ref{Theorem:RepresProspRes} (B1)]
For each $i \in \mathcal{Z}$, let $\tilde V^i$ be  defined by
\begin{align*}
	\tilde V^i(t)= \frac{\E\bigg[ \mathds{1}_{\{Z(t)=i\}}\int_{(t  ,\infty)}\frac{1}{\kappa(u)}\d B(u)\bigg]}{\E[ \mathds{1}_{\{Z(t)=i\}}]},
\end{align*}
using the convention $0/0:=0$. For $i \in \mathcal{Z}$ and $n \in \mathbb{N}$, let $\tau^i_n$ and $\sigma^i_n$ be the random times at which $Z$ enters and leaves state $i$ for the $n$-th time (where the initial state at time zero is also considered a jump). For paths where $Z$ has only a finite number of jumps to state $i$, we set all subsequent jump times equal to infinity.  According to Christiansen (2021, equation 4.6), there exist null sets $A^i_n$ such that
\begin{align}\label{PathwiseFiniteSumpremum}
	 \mathds{1}_{\Omega \setminus A^i_n}\sup_{t \in [0,\infty)} \frac{\mathds{1}_{\{\tau^i_n\leq t  < \sigma^i_{n}\}}}{\E[\mathds{1}_{\{\tau^i_n\leq t  < \sigma^i_{n}\}}]}< \infty,
\end{align}
under the conventions $0/0:=0$ and $1/0:=\infty$. 
The countable union $A := \bigcup_{i \in \mathcal{Z}} \bigcup_{n \in \mathbb{N}} A_n^i$ is still a null set.  Let $\tilde V$ be defined as
\begin{align*}
	\tilde V(t) := \mathds{1}_{[0,T)}(t)\mathds{1}_{\Omega \setminus A} \sum_{i \in \mathcal{Z}} \mathds{1}_{\{Z(t)=i\}} \tilde V^i(t) , \quad t \in [0,\infty).
\end{align*}
 It holds that
$$\E[|\tilde V(t)|] \leq  \sum_{i \in \mathcal{Z}}  \bigg| \E\bigg[ \mathds{1}_{\{Z(t)=i\}}\int_{(t  ,\infty)}\frac{1}{\kappa(u)}\d B(u)\bigg]\bigg|< \infty .$$
To see that the second term is indeed finite, use the upper estimate \eqref{VariationOfBdiscounted}, the assumption \eqref{NijFiniteExpectation}, and  the fact that $\mathcal{Z}$ is finite.
By construction,  $\tilde V(t)$ is measurable with respect to the completed sigma-algebra generated by $Z(t)$ and almost surely equal to 
\begin{align}\label{CondExpectRepresOftildeV}
	\tilde V(t) =\E \bigg[ \int_{(t,T]} \frac{1}{\kappa(u)}\d B(u)\bigg| Z(t)\bigg].
\end{align} 
Since $Z$ is a càdlàg process, there can be at most finitely many jumps in finite time, i.e.
$$ \eta^i := \sum_{n \in \mathbb{N}} \mathds{1}_{\{\tau_n^i\leq T\} } < \infty.$$
By applying the dominated convergence theorem in the two expectations of the representation formula
\begin{align*}
	\tilde V(t) = \mathds{1}_{[0,T)}(t) \sum_{i \in \mathcal{Z}} \sum_{n \leq \eta^i}  \mathds{1}_{\Omega \setminus A} \frac{\mathds{1}_{\{\tau^i_n\leq t  < \sigma^i_{n}\}}}{\E[\mathds{1}_{\{Z(t)=i\}}]}  \E\bigg[ \mathds{1}_{\{Z(t)=i\}}\int_{(t  ,\infty)}\frac{1}{\kappa(u)}\d B(u)\bigg],
\end{align*}
using  \eqref{VariationOfBdiscounted}  as majorant in the second expectation,
 we can show that $\tilde V$ has càdlàg paths, since  \eqref{PathwiseFiniteSumpremum} guarantees that the denominator is bounded away from zero  on $\{\tau^i_n\leq t  < \sigma^i_{n}\} \setminus A$. 
The latter property of the denominator also guarantees that each of the finitely many addends has paths of finite variation, provided that both expectations are finite variation functions in $t$ (see Lemma \ref{lemma: finite variation}). Indeed,  using \eqref{VariationOfBdiscounted},  \eqref{NijFiniteExpectation},  and the fact that total variation of $t \mapsto \mathds{1}_{\{Z(t)=i\}} $  on $[0,T]$ is bounded by $ \sum_{j:j \neq i} (N^{ji}(T) +N^{ij}(T))$ (see \eqref{Equation: Identity counting process}), both expectations  are finite variation functions on $[0,T]$. This means that $\tilde V$ has  càdlàg paths of finite variation, and since it is adapted, it is a semimartingale. 

 From  \eqref{BSDEtilde} and \eqref{BSDE2tilde} we get 
$$ \int_{(t,T]} \frac{1}{\kappa(u)} \d M(u) =  \int_{(t,T]}  \frac{1}{\kappa(u)} \d B(u) - \tilde V(t).$$
Taking conditional expectations with respect to $Z(t)$ on both side of this equation gives the unbiasedness condition (b1) because of   \eqref{CondExpectRepresOftildeV}. 
 Altogether, this means that the semimartingale $V:=\kappa \tilde V$ has all the properties of Theorem \ref{TheoreM:ExistenceUniqueness}(iii). Furthermore, $V$ satisfies the equation (B1) of Theorem \ref{Theorem:RepresProspRes}.

Suppose that  $V'=\kappa \tilde V'$ is another semimartingale  with properties of Theorem \ref{TheoreM:ExistenceUniqueness}(iii). 
Then \eqref{BSDEtilde} and  \eqref{BSDE2tilde} almost surely imply equation \eqref{Consequenceof7172}.
By taking the conditional expectation with respect to $Z(t)$ on both sides of \eqref{Consequenceof7172} and applying (b1), we obtain $\tilde{V}(t) -\tilde V'(t)=0$ almost surely. This verifies the uniqueness statement of  Theorem \ref{TheoreM:ExistenceUniqueness}(iii).
\end{proof}

\begin{proof}[Proof of Theorem \ref{TheoreM:ExistenceUniqueness} (iv) and Theorem \ref{Theorem:RepresProspRes} (B2)]
	Let $\tilde V^i$, $i \in \mathcal{Z}$, be the unique càdlàg, finite variation solution on $[0,T]$ of the discounted Thiele equation \eqref{DiscountedThieleEquation}. 
	Let $\tilde V$ be defined by 
	 $$\tilde V(t)= \sum_{i \in \mathcal{Z}} \mathds{1}_{\{Z(t)=i\}}\tilde V^i(t),$$ which is
	equivalent to saying that $V= \kappa \tilde V$ is  defined by equation (B2) in Theorem \ref{Theorem:RepresProspRes}. 
	As we explained in the previous proof,  the càdlàg processes $t \mapsto \mathds{1}_{\{Z(t)=i\}} $, $i \in \mathcal{Z}$,  have paths of finite variation on $[0,T]$. 	
	Since $\tilde V^i$, $i \in \mathcal{Z}$, are also càdlàg,  finite variation  functions on $[0,T]$, the process $\tilde V$ has the same properties (see Lemma \ref{lemma: finite variation}). Since the  processes $t \mapsto \mathds{1}_{\{Z(t)=i\}} $, $i \in \mathcal{Z}$, are adapted, $\tilde V$ is a  semimartingale. By construction, $\tilde V(t)$ is measurable with respect to $\sigma(Z(t))$.  Since the  finite variation property implies that the functions $\tilde V^i$, $i \in \mathcal{Z}$, are bounded on $[0,T]$, the process $\tilde V$ is bounded, as well. 
	
	The product rule, \eqref{Equation: Identity counting process} and  \eqref{Equation: discounted Thiele equation} give
	\begin{align*}
		\d \tilde V(t) &= \sum_{i\in\Z} \Big(\mathds{1}_{\{Z(t-)=i\}} \d \tilde V^i(t) + \tilde V^i(t)  \d \mathds{1}_{\{Z(t)=i\}}\Big) \\
		&=   - \frac{1}{\kappa(t)}\d B(t) \\
		& \quad  +\sum_{i,j:i \neq j} \mathds{1}_{\{Z(t-)=i\}}\bigg(\frac{1}{\kappa(t)} b^{ij}(t)+ \tilde V^j(t)-\tilde V^i(t)\bigg) \Big(\d N^{ij}(t) -\d\lambda^{ij}(t)\Big).
	\end{align*}
	Let $J$ be a bounded, càdlàg function with the property that $J(t-)$ is $\sigma(Z(t-))$-measurable at each time $t$.  
	From the latter equation and \eqref{BSDEtilde}, we obtain
\begin{align}\label{Equation:JMandJinfmartingale}\begin{split}
	&\E\bigg[\int_{(t,T]} J(u-)\d M(u)\bigg] \\
	&=  \sum_{i,j:i \neq j}\E\bigg[\int_{(t,T]} J(u-) \mathds{1}_{\{Z(u-)=i\}} R^{ij}(u) \Big(\d N^{ij}(u) -\d\lambda^{ij}(u)\Big)\bigg]
\end{split}\end{align}
for $R^{ij}(t):= b^{ij}(t)+  V^j(t)- V^i(t)$. 

According to the factorization lemma,  for each $t\in(0,\infty)$ there exists a mapping $f_t:\mathcal{Z}\rightarrow \mathbb R$ such that $J(t-)=f_t(Z(t-))$. Since $J$ is bounded, there exists a $C< \infty$ such that $\vert J\vert \leq C$. We can choose the mappings $f_t$ such that $\vert f_t\vert\leq C$ for all $t\in(0,\infty)$. For $n\in\mathbb N$ we define 
$$f_n(t,i)\coloneq f_{t_n}(i), \quad t_n\coloneq \frac{\lfloor t2^n\rfloor}{2^n}, \,i\in\mathcal Z,\, t\in [0,\infty).$$
Since these functions are step functions, they are Borel measurable. The limit
$$ g(t,i) \coloneq \liminf_{n\rightarrow\infty} f_n(t,i), \quad i\in\mathcal Z,\, t\in [0,\infty),$$
is also Borel measurable and satisfies $ |g| \leq C$. 
 It holds that
\begin{align*}
	g(t,Z(t-)) &= \liminf_{n\rightarrow\infty} f_n(t,Z(t-))\\
	&= \liminf_{n\rightarrow\infty} f_{t_n}(Z(t-))\\
	&= \liminf_{n\rightarrow\infty} f_{t_n}(Z(t_n-)),
\end{align*} 
where the last equality holds for all sufficiently large $n$ since $Z$ is a jump process with càdlàg paths and $t_n\uparrow t$ for $n\rightarrow\infty$. Since $J$ also has càdlàg paths, we can conclude that
\begin{align*}
	g(t,Z(t-)) &=\liminf_{n\rightarrow\infty}f_{t_n}(Z(t_n-))\\
	&= \liminf_{n\rightarrow\infty} J(t_n-)\\
	&= J(t-).
\end{align*}

Using the Borel-measurable and bounded mapping $g$, the second line of \eqref{Equation:JMandJinfmartingale} is equal to 
\begin{align*}
  \sum_{i,j:i \neq j}\E\bigg[\int_{(t,T]} g(u,i) \mathds{1}_{\{Z(u-)=i\}} R^{ij}(u) \Big(\d N^{ij}(u) -\d\lambda^{ij}(u)\Big)\bigg],
\end{align*}
where the integral is interpreted as a pathwise Lebesgue-Stieltjes integral.
Each expectation of this sum is zero, since the equation $\mathds{1}_{\{Z(t-)=i\}}\d N^{ij}(t)= \d N^{ij}(t)$ and  Proposition \ref{CampbellTheorem} yield
\begin{align*}
	&\E\bigg[\int_{(t,T]} g(u,i) \mathds{1}_{\{Z(u-)=i\}} R^{ij}(u) \d N^{ij}(u)
	 \bigg]\\
	 &=\int_{(t,T]} g(u,i) R^{ij}(u) \d \E [N^{ij}(u)] \\
	 &= \int_{(t,T]} g(u,i) R^{ij}(u)  \E[\mathds{1}_{\{Z(u-)=i\}}  ]\d \lambda^{ij}(u)\\
	 &=\E\bigg[\int_{(t,T]} g(u,i) \mathds{1}_{\{Z(u-)=i\}} R^{ij}(u) \d \lambda^{ij}(u)
	 \bigg].
\end{align*}
This implies that \eqref{Equation:JMandJinfmartingale} is zero, which means that  the unbiasedness condition (b2) is satisfied.  Altogether, this means that the semimartingale $V:=\kappa \tilde V$ has all the properties of Theorem \ref{TheoreM:ExistenceUniqueness}(iv). By definition, $V$ satisfies the equation (B2) of Theorem \ref{Theorem:RepresProspRes}. 

Suppose that  $V'$ is another semimartingale with the properties of Theorem \ref{TheoreM:ExistenceUniqueness}(iv). 
 The equations \eqref{BSDE}\&\eqref{BSDE2}, which are equivalent to \eqref{BSDEtilde}\&\eqref{BSDE2tilde}, give
\begin{align*}
	&\int_{(t, T]}J(u-) \d (V-V')(u) - \int_{(t, T]} J(u-)(V-V')(u-) \d \Phi(u)\\ &=  	\int_{(t, T]}J(u-)\d (M-M')(u).
\end{align*}
The unbiasedness property (b2)  implies that
\begin{align*}
	\E\bigg[\int_{(t, T]}J(u-) \d (\tilde V - \tilde V')(u) - \int_{(t, T]} J(u-)(V-V')(u-) \d \Phi(u)\bigg]=0.
\end{align*}
The process  $W:=V-V'$ is adapted, bounded, and  càdlàg.  By setting $J:=W$, from the latter equation we  obtain 
	\begin{equation} \label{Equation: Representation W(t-)dW(t)}
		\E\bigg[\int_{(t, T]} W(s-)\d W(s)\bigg] = \E\bigg[\int_{(t, T]} (W(s-))^2\d\Phi(s)\bigg].
	\end{equation}
	Further, we have by the product rule 
	$$ \d (W(t))^2 = 2W(t-)\d W(t) + \Delta W(t)\d W(t).$$
	Because $V(T)=\tilde{V}(T)=0$, we have $W(T)=0$, and  therefore we get
	\begin{align*}	
		W(t)^2 &= -2 \int_{(t,T]}W(s-)\d W(s) - \int_{(t,T]}\Delta W(s)\d W(s) \\
		&= -2 \int_{(t,T]}W(s-)\d W(s) - \sum_{t<s\leq T}\big(\Delta W(s)\big)^2.
	\end{align*}
	Taking expectations and using \eqref{Equation: Representation W(t-)dW(t)} gives
	\begin{align*}
		\E\big[W(t)^2\big] &= -2 \E\bigg[\int_{(t,T]} W(s-)\d W(s)\bigg] - \sum_{t<s\leq T}\E\bigg[(\Delta W(s))^2\bigg]\\
		&= - 2 \E\bigg[\int_{(t, T]} (W(s-))^2\d\Phi(s)\bigg]  - \sum_{t<s\leq T}\E\bigg[\big(\Delta W(s)\big)^2\bigg]\\
		& \leq 0.
	\end{align*}
	This implies that  $W(t)=V(t)-V'(t)=0$ almost surely, which confirms the uniqueness statement of  Theorem \ref{TheoreM:ExistenceUniqueness}(iv).
\end{proof}

\section{Examples from insurance practice} \label{Section: Discrete-time modeling}

Here, we examine two examples from Germany in which actuaries calculate prospective reserves of type (B2) rather than conditional expectations. Since annual discrete-time modeling is common practice in Germany, we simplify our general framework of continuous-time modeling to this annual discrete-time modeling:
~	\begin{itemize}
		\item[(i)]  Let $T$ be an integer. 
		\item[(ii)]  Let the multi-state process $Z$ only jump at integer times.
		\item[(iii)] Let the sojourn payment functions $B^i$, $i\in\Z$, be pure jump functions that jump only at integer times.
	\end{itemize}
The assumptions imply that insurance payments can only occur at integer times. 
The second assumption means that the cumulative transition intensities according to \eqref{DefOflambda}  are  pure jump functions that only jump  at integer times, with the jump heights representing the yearly transition probabilities
$$  \Delta \lambda^{ij}(t) = \mathbb{P}[ Z(t)=j| Z(t-1)=i]\eqcolon p_{t-1}^{ij}, \quad t \in \mathbb{N},\, i,j \in \mathcal{Z},\, i \neq j.$$
From the discounted version of Thiele's equation \eqref{Equation: discounted Thiele equation} we get 
$$ \tilde{V}^i(t)-\tilde{V}^i(t-1) = -\frac{1}{\kappa(t)}\Delta B^i(t) - \sum_{j:j \neq i}\bigg(\frac{1}{\kappa(t)}b^{ij}(t)+\tilde{V}^j(t)-\tilde{V}^i(t)\bigg)\Delta \lambda^{ij}(t)$$
for $t\in\{1,\dots, T\}$ and $i \in \mathcal{Z}$.
We can rewrite this equation  into the recursion equation 
\begin{align}\label{RecursionFormula} V^i(t-1) = \frac{\kappa(t-1)}{\kappa (t)} \bigg( p_{t-1}^{ii}V^i(t)  + \Delta B^i(t) + \sum_{j:j \neq i}\bigg(b^{ij}(t)+V^j(t)\bigg)p_{t-1}^{ij}\bigg)
\end{align}
for $t\in\{1,\dots, T\}$ and $i \in \mathcal{Z}$. This recursion equation can be solved backwards, starting from  $\tilde{V}^i(T)=0$, $i \in \mathcal{Z}$.
Plugging the solution into the formula 
$$ V(t) = \sum_{i \in \mathcal{Z}}\mathds{1}_{\{Z(t)=i\}}V^i(t) $$
gives the prospective reserve of type (B2) at the integer times $ t\in\{0,\dots, T\}$.

\begin{example}[Pension insurance]
	The  German standard pension model distinguishes between the following states: 'active', 'disabled', 'retired', 'dead', and further states concerning dependants. The state 'retired' is needed to mark the start of the old age pension since the retirement age is flexible.  The German life tables for retired individuals do not distinguish between those who were active and those who were disabled before retirement,  see  Heubeck et al.~(2006). This means that these tables ignore non-Markovian effects and describe averaged transition rates of type \eqref{DefOflambda}. Nevertheless, German pension actuaries calculate in the way of  \eqref{RecursionFormula}. 	This means they calculate prospective reserves  of type (B2), which are different from the expectations-based prospective reserves. 
\end{example}

\begin{example}[Term life insurance]
	Many German life insurers  use  separate mortality tables for smokers and non-smokers in 
	term life insurance.  As an individual's habits may change during the contract term, we can think of this setting as a three-state model with the states 'non-smoker', 'smoker', and 'dead'.  
	Although past smoking habits have a significant impact on mortality, the German tables  only distinguish between the current smoker status, see Bauer et al.~(2022). This means that these tables ignore non-Markovian effects and describe averaged transition rates of type \eqref{DefOflambda}.   Nevertheless, German actuaries calculate in the way of  \eqref{RecursionFormula}. 	This means they calculate prospective reserves  of type (B2), which are different from the expectations-based prospective reserves. 
\end{example}

\section{Conclusion} \label{Section: Conclusion}

Generally speaking, prospective reserves are predictors of remaining future insurance liabilities. Textbooks on life insurance focus almost exclusively on expectation-based predictors, although this is not always consistent with actuarial practice. We have introduced a more general definitional framework based on desirable properties of unbiasedness. While our approach is new in the scientific literature, it describes calculation methods that have long been used in practice--namely, in cases where non-Markovian effects are disregarded in the calculations.  In other words, our concept successfully reconciles theory and practice.

From a theoretical perspective, definitions (C1) and (C2) are always preferable to definition (B2) because they always make use of the maximum available information. However, while the calculation of (B2) just needs the averaged transition rates \eqref{DefOflambda}, for  (C1) and (C2) we need path-dependent transition rates. 
Definition (B1) also requires path-dependent transition rates since it solves a non-monotone Thiele equation of the form  described in Christiansen \& Furrer (2021). Estimating path-dependent transition rates requires far more data, as it is necessary to distinguish between many more scenarios. Moreover, the data must be longitudinal and cover sufficiently long periods of time to allow path-dependencies to be observed. 
Actuaries may find themselves in situations where path-dependent transition rates are unavailable. In such cases, definition (B2) is the only way to calculate individual reserves.

\begin{appendices}
	\section*{Declaration}
	The authors report generative AI was not used in their research or preparation of this manuscript.
	
	\section*{References}
	
	\bigskip {\small
		\begin{list}{}{\leftmargin1cm\itemindent-1cm\itemsep0cm}

			\item{Asmussen, S., Steffensen, M., 2020. Risk and Insurance: A Graduate Text. Springer Nature, Cham.}
			
			\item{Bauer, M., Bökenheide, C., Bur, E., Dahmen, J., Gehling, T., Krüger, R.,  Nagel, C.,  Pallenberg, C.,  Pasdika, U.,  Quapp, N., 
				Rilke, F.,  Rösgen, M.,  Rummelshaus, H.,  Schmitz, V., Spier, R.,  Vogt, M., Waldenmaier, H.P., 2022. Raucher- und Nichtrauchersterbetafeln
				für Lebensversicherungen mit Todesfallcharakter. Fachgrundsatz der Deutschen Aktuarvereinigung.
				
				 \url{https://aktuar.de/content/PDF/Fachwissen/2022-11-29_DAV-Richtlinie_Herleitung_DAV2008T_R_NR.pdf}} (Access Date: 02.12.2026)
				
			\item{Christiansen, M.C., 2010. Biometric worst-case scenarios for multi-state life insurance policies. Insurance: Mathematics and Economics 47, 190-197.}
			
			\item{Christiansen, M.C., 2021. Time-dynamic evaluations under non-monotone information generated by marked point processes. Finance and Stochastics 25/3, 563-596.}
			\item{Christiansen, M.C., Furrer, C., 2021. Dynamics of state-wise prospective reserves in the presence of non-monotone information. Insurance: Mathematics and Economics 97, 81-98.}
			
			\item{Christiansen, M.C., Djehiche, B., 2025. As-If-Markov Reserves for Reserve-Dependent Payments. Insurance: Mathematics \& Economics 124.}
			
			\item{Dickson, D.C.M., Hardy, M.R., Waters, H.R.,  2009. Actuarial Mathematics for Life Contingent Risks. Cambridge University Press.}
			
			\item{Djehiche, B., Löfdahl, B., 2016. Nonlinear reserving in life insurance: Aggregation and mean-field approximation. Insurance: Mathematics and Economics, 69, 1-13.}
			
			\item{Heubeck, K., Herrmann, R., D’Souza, G., 2006. Die Richttafeln 2005 G -- Modell, Herleitung, Formeln --. Blätter der DGVFM 27, 473-517. 
			}
			
			\item{Jacod, J., Shiryaev, A., 2003. Limit theorems for stochastic processes. Springer Science \& Business Media.}
			
			\item{Janssen, J., Manca, R., 2007. Semi-Markov risk models for finance, insurance and reliability. Springer Science \& Business Media.}
			
			\item{Klenke, A., 2020. Probability theory: a comprehensive Course (3rd edition). Springer, London.}
			
			\item{Koller, M., 2012. Stochastic models in life insurance. Springer Science \& Business Media.}
			
			\item{Last, G., Brandt, A., 1995. Marked Point Processes on the Real Line: The Dynamic Approach. Springer, New York.}
			
			\item{Milbrodt, H., Helbig, M., 1999. Mathematische Methoden der Personenversicherung. De Gruyter, Berlin.}
			
			\item{Norberg, R., 1991. Reserves in life and pension insurance. Scandinavian Actuarial Journal 1991(1), 3-24.
			}
			
			\item{Pluhar, M., 2020.  Finding Markovian Models for Insurance Processes	by Expanding State Spaces. Doctoral dissertation, Carl von Ossietzky University of Oldenburg. \url{https://oops.uni-oldenburg.de/4707/1/plufin20.pdf}}
				
			\item{Protter, P. E., 2005. 		 Stochastic Integration and Differential Equations (corrected 3rd printing). Springer, New York.}

	\end{list}}
	
	\section{Auxiliary results}
	The following proposition is the Campbell theorem for Lebesgue-Stieltjes integrals.
	\begin{proposition}[Campbell theorem]\label{CampbellTheorem}
		Let $X$ be a non-decreasing càdlàg process that is integrable at each time point and  $f$ a  measurable function that is bounded. Then  $t \mapsto \E[X(t)]$ is a  non-decreasing càdlàg function and 
		$$ \E\bigg[\int_{(0,t]} f(u) \d X(u) \bigg] = \int_{(0,t]} f(u) \d \E [X(u)], \quad t \in [0,\infty). $$
	\end{proposition}
	\begin{proof}
		We approximate the measurable function $f$ for $u\in(0,t]$ by 
		$$ f_n(u)\coloneq \sum_{k=-Mn}^{Mn-1}\frac{k}{n}\mathds{1}_{A_{k,n}}(u),$$
		where $A_{k,n}=\{u\in(0,t]:k/n\leq f(u)<(k+1)/n\} = f^{-1}([k/n,(k+1)/n))$ is a Borel set as $f$ is measurable. It holds $f_n\rightarrow f$ pointwise. By the dominated convergence theorem  we get
		$$ \int_{(0,t]}f_n(u)\d X(u) \rightarrow \int_{(0,t]}f(u)\d X(u) \textrm{ for }n\rightarrow\infty.$$
		Using the dominated convergence theorem for the expected value we get 
		$$ \E\bigg[\int_{(0,t]}f(u)\d X(u)\bigg]=\E\bigg[\lim_{n\rightarrow\infty}\int_{(0,t]}f_n(u)\d X(u)\bigg] = \lim_{n\rightarrow\infty}\E\bigg[\int_{(0,t]}f_n(u)\d X(u)\bigg].$$
		The proof is concluded by utilizing the linearity of the integral and the fact that $\E[\int_{(0,t]}\mathds{1}_{A_{k,n}}(u)\d X(u)]=\int_{(0,t]}\mathds{1}_{A_{k,n}}(u)\d\E[X(u)]$ for Lebesgue-Stieljes type integrals and then applying the dominated convergence theorem to integrals with $u\mapsto \E[X(u)]$ as the integrator. 
	\end{proof}

	\begin{proposition}\label{Prop:Thielehasuniquesolution}
	The backward equation \eqref{THieleEq} with terminal conditional of zero has a unique càdlàg, finite variation solution  on $[0,T]$. 
	\end{proposition}
	\begin{proof} \label{Proof: Uniqueness Thiele Equation}
		The proof employs a fixed-point argument based on the work of Christiansen (2010), with two necessary corrections applied. The first correction is that we equivalently replace $V$ by the discounted prospective reserve $\tilde V := V /\kappa $.   The second correction is a slight redefinition of the norm of the Banach space.
		
		Appying the product rule on the equation $\tilde{V}(t)=\disc{t}V(t)$ and  using that $\d \disc{t}=\frac{-\kappa(\d t)}{\kappa(t)\kappa(t-)}$, cf.~Last \& Bandt (1995, Corollary A4.8), we obtain the equation 
		\begin{align}\label{DiscountedThieleEquation}
			\d\tilde{V}^i(t) = -\frac{1}{\kappa(t)}\d B^i(t)-\sum_{j:j\neq i}\Big(\frac{1}{\kappa(t)}b^{ij}(t)+\tilde{V}^j(t)-\tilde{V}^i(t)\Big)\d\lambda^{ij}(t),
		\end{align} 
		which is equivalent to Thiele's equation \eqref{THieleEq}. It remains to proof that this alternative equation with terminal condition $\tilde V^i(T)=0$ has a unique solution on $[0,T]$. 
		
		For any $\beta \in (0,\infty)$, let $\mathbb{H}_\beta $ the Banach space of the measurable functions $Y:[0,T] \rightarrow \mathbb{R}^{\vert \Z\vert}$ with  $\|Y\|_\beta<\infty$, where
		\begin{equation*}
			\|Y\|_\beta :=\sum_{i\in\Z}\int_{(0,T]} \vert Y_i(t) \vert \mathrm{e}^{\beta\gamma(t-)} \d \gamma(t)
		\end{equation*}
		and $\gamma(t):=\sum_{i,j:i\neq j}\lambda^{ij}(t)$. Due to the  assumption \eqref{FiniteLambdaAssumption}, the non-decreasing, non-negative càdlàg function $\gamma$ is bounded on $[0,T]$.
		We define a mapping $\Phi:\mathbb{H}_\beta\rightarrow\mathbb{H}_\beta$ by
		$$ \Phi_i(Y)(t):=\int_{(t,T]}\frac{1}{\kappa(s)}\d B^i(s)+\sum_{j:j\neq i}\int_{(t,T]}\Big(\frac{1}{\kappa(s)}b^{ij}(s)+Y^j(s)-Y^i(s)\Big)\d\lambda^{ij}(s).$$
		
		According to the assumptions made in  Section \ref{Section: Framework}, there exists a finite constant $c < \infty$ such that 
		\begin{align*}
			\int_{(0,T]}|\d B^i(u)|+ |b^{ij}(t)| +\kappa(t)  + \frac{1}{\kappa(t)} \leq c, \quad t\in[0,T],\, i,j \in \mathcal{Z}, \, i \neq j.
		\end{align*}
		First, we show that the zero function is an element of $\mathbb{H}_\beta $. Indeed, it holds that 
		\begin{align*}\allowdisplaybreaks
			\|\Phi(0)\|_\beta 
			&= \sum_{i \in \mathcal{Z}}\int_{(0,T]}e^{\beta\gamma(t-)}\vert \Phi_i(0)(t)\vert\d\gamma(t)\\
			&\leq \sum_{i\in\Z} \int_{(0,T]}\bigg(\int_{(t,T]}c\,\vert\d B^i(s)\vert + \sum_{j:j\neq i}\int_{(t,T]}c^2\d\lambda^{ij}(s)\bigg)\mathrm{e}^{\beta\gamma(t-)} \d\gamma(t)\\
			&\leq \sum_{i\in\Z} \int_{(0,T]}(c^2 + c^2\gamma(T))\mathrm{e}^{\beta\gamma(t-)} \d\gamma(t)\\
			& < \infty
		\end{align*}
		since the monotone function $\gamma$ is bounded on $[0,T]$. 
		Now let $Y,U\in\mathbb{H}_\beta$. Then, using Fubini's theorem, we get
		\begin{align*}
			&\|\Phi(Y)-\Phi(U)\|_\beta\\
			&= \sum_{i\in\Z}\int_{(0,T]} \bigg\vert\sum_{j:j\neq i}\int_{(t,T]}\bigg(Y^j(s)-U^j(s)-(Y^i(s)-U^i(s))\bigg)\d\lambda^{ij}(s) \bigg\vert \mathrm{e}^{\beta\gamma(t-)} \d\gamma(t)\\
			&\leq \sum_{i\in\Z}\int_{(0,T]} \sum_{j\in\Z}\int_{(t,T]}\big|Y^j(s)-U^j(s)\big| \d\gamma(s)  \mathrm{e}^{\beta\gamma(t-)} \d\gamma(t)\\
			& = \sum_{i\in\Z} \sum_{j\in\Z} \int_{(0,T]} \int_{(0,s)}  \mathrm{e}^{\beta\gamma(t-)} \d\gamma(t)\big|Y^j(s)-U^j(s)\big| \d\gamma(s).
		\end{align*}
		Let $\gamma^c$ denote the continuous part if $\gamma$.
		Since the inequality $x\leq \mathrm{e}^x-1$ and Itô's formula give us
		\begin{align*}
				 \int_{(0,s)}  \mathrm{e}^{\beta\gamma(t-)} \beta \d\gamma(t)  &\leq    \int_{(0,s)}  \mathrm{e}^{\beta\gamma(t-)} \beta \d\gamma^c(t) + \sum_{0<t<s}  \mathrm{e}^{\beta\gamma(t-)} \Big( \mathrm{e}^{\beta\Delta \gamma(t)} -1  \Big)  \\
				 &= \int_{(0,s)} \d \Big( \mathrm{e}^{\beta\gamma(t)}\Big)\\
				 &\leq  \mathrm{e}^{\beta\gamma(s-)} , 
		\end{align*}
		we can conclude that 
		\begin{align*}
			\|\Phi(Y)-\Phi(U)\|_\beta
			& \leq  \sum_{i\in\Z} \sum_{j\in\Z} \int_{(0,T]}  \frac{1}{\beta}  \mathrm{e}^{\beta\gamma(s-)} \big|Y^j(s)-U^j(s)\big| \d\gamma(s)\\
			& = | \mathcal{Z}| \frac{1}{\beta} \|Y-U\|_\beta\\
			&  = \frac{1}{2}\|Y-U\|_\beta
		\end{align*}
		for $\beta := (2 | \mathcal{Z}|)^{-1}$.  First of all, this confirms that $\Phi$  indeed maps  into $\mathbb{H}_\beta$, since  for any $Y\in\mathbb{H}_\beta$ our above calculations give
		\begin{align*}
			\| \Phi(Y)\|_\beta &\leq \|\Phi(Y)-\Phi(0)\|_\beta + \|\Phi(0)\|_\beta\\
			&\leq \frac{1}{2}  \|Y\|_\beta + \|\Phi(0)\|_\beta\\
			&<\infty.
		\end{align*}
		Second, we can conclude that $\Phi$ is a contraction mapping, so it must have a unique fixed-point in the Banach space $\mathbb{H}_\beta$.  Any càdlàg, finite variation solution of the backward equation \eqref{DiscountedThieleEquation} is a fixed-point of $\Phi$, and vice versa.  Therefore, we can conclude that Thiele's equation has a unique solution. 
		
		Now we proof that the unique solution $(V^i)_{i \in \mathcal{Z}}$ has finite variation on $[0,T]$. According to \eqref{DiscountedThieleEquation}, it holds that
\begin{align}\label{VitildeRepresentation}
	 \tilde{V}^i(t) = \int_{(t,T]}\frac{1}{\kappa(s)}\d B^i(s) + \sum_{j:j\neq i}\int_{(t,T]}\bigg(\frac{1}{\kappa(s)}b^{ij}(s)+\tilde{V}^j(s)-\tilde{V}^i(s)\bigg)\d\lambda^{ij}(s).
\end{align}
The first integral is a  finite variation function as a mapping of $t$, since $1/\kappa$ is bounded  on $[0,T]$ and $B^i$ is a finite variation function by assumption.
The mapping
$$ t \mapsto \sum_{j:j\neq i}\int_{(t,T]}\frac{1}{\kappa(s)}b^{ij}(s)\d\lambda^{ij}(s)$$
is also  a  finite variation function, since the integrand is bounded and the integrator has finite variation on $[0,T]$. 
The total variation on $[0,T]$ of the function 
$$ t \mapsto \sum_{j:j\neq i}\int_{(t,T]}( \tilde{V}^j(s)-\tilde{V}^i(s))\d\lambda^{ij}(s)$$
 is bounded by  $( |\mathcal{Z}|-1) \|(\tilde V^i)_{i \in \mathcal{Z}} \|_{\beta}$, which is finite since
 \begin{align*}
 	\Vert (\tilde V^i)_{i\in\Z}\Vert_\beta &= \sum_{j\in\Z}\int_{(0,T]}e^{\beta\gamma(u-)}\vert \tilde V^j(u)\vert\d\gamma(u) \\
 	&\leq \big(\sup_{u\in(0,T]}\frac{1}{\kappa(u)}\big)\sum_{j\in\Z}\int_{(0,T]}e^{\beta\gamma(u-)}|V^j(u)|\d\gamma(u)\\
 	&=\sup_{u\in(0,T]}\frac{1}{\kappa(u)}\Vert (V^i)_{i\in\Z}\Vert_\beta\\
 	&<\infty.
 \end{align*}
 All in all, we can conclude that  the function \eqref{VitildeRepresentation}  is   has finite variation on $[0,T]$ and is càdlàg. Since $\kappa$ also is càdlag and has  finite variation  on $[0,T]$, we can conclude that the same properties for 
$ V^i(t)= \kappa(t) \tilde V^i(t)$ (Lemma \ref{lemma: finite variation}).
\end{proof}

\begin{lemma} \label{lemma: finite variation}
	Let $f,g$ be two functions of finite variation on compacts. Then $fg$ also has finite variation on compacts.
	If $1/g$ is bounded, then $f/g$ also has finite variation on compacts.
\end{lemma}
\end{appendices}

\end{document}